\documentclass[11pt]{amsart}

\title[Singularities in a vortex sheet model with surface tension]{Isolated singularities in a Hamiltonian model for the vortex sheet with surface tension}

\author{David M. Ambrose}
\address{Department of Mathematics, Drexel University, Philadelphia, PA 19104 USA}
\email{dma68@drexel.edu}

\author{Michael Siegel}
\address{Department of Mathematical Sciences, New Jersey Institute of Technology, Newark, NJ  07102 USA}
\email{misieg@njit.edu}

\usepackage{amsmath}
\usepackage{amsthm}
\usepackage{amssymb}
\usepackage{graphicx} 
\usepackage{booktabs}

\newtheorem{theorem}{Theorem}

\dedicatory{Dedicated with great admiration and appreciation to our friend Walter Strauss.}

\begin{document}

\begin{abstract} We introduce a model, developed in conjuction with John Hunter, of the vortex sheet with surface tension.
The model system is simplified compared to the full equations of motion in that it involves Hilbert transforms rather than the 
more complicated Birkhoff-Rott integral.  However, the model maintains significant desirable
features of the full vortex sheet evolution equations, such as having Hamiltonian structure and maintaining the leading-order
terms of the full evolution equations, including transport terms.  We make a numerical study of singularity formation for the
Hamiltonian model, finding blowup in the model's analogues of curvature and vortex sheet strength.  These singularities
occur just after the first overturning of the interface, and are not associated with any self-intersection of the interface.
The blowup in curvature and vortex sheet strength is self-similar, and we characterize the similarity exponents. 
\end{abstract}

\maketitle

\section{Introduction}

In the density-matched vortex sheet with surface tension, two incompressible, irrotational, immiscible fluids can shear past each other.  
The fluids are identified as an upper fluid and a lower fluid, which each have the same constant densitiy. 
The interface between the two fluids is a one-dimensional curve, which we take to be horizontally
periodic.  There is generally a jump in tangential velocity across this curve, while normal velocity is continuous.  The surface tension enters through
the Laplace-Young jump condition for the pressure, which says that this jump in pressure is proportional to the curvature of the interface.
Since the fluids are irrotational but there is a jump in velocity at the interface, the vorticity, $\omega,$ in the fluid is given by
\begin{equation}\label{singularVorticity}
\omega=\gamma\delta_{C},
\end{equation}
where $\gamma$ is an amplitude (known as the vortex sheet strength) and $\delta_{C}$ is the Dirac mass centered on the curve, $C,$ 
which is the boundary between the two fluids.

We investigate singularity formation in a model for the motion of the vortex sheet with surface tension.  The form of the vorticity, \eqref{singularVorticity},
together with the Biot-Savart law for recovering velocity from vorticity, implies that the velocity can be expressed in terms of a singular integral,
the Birkhoff-Rott integral.  We will give the exact form of the Birkhoff-Rott integral below.  In both the development of efficient numerical methods
for the vortex sheet problem \cite{HLS1}, \cite{HLS2}, as well as analytical work on the well-posedness of the initial value problem \cite{SIMA}, \cite{BHL},
a key step is approximation of the Birkhoff-Rott integral by a simpler singular integral operator, the Hilbert transform.  We make this approximation
and some other simplifications to arrive at our model system.

This model system was derived by the first author and John Hunter \cite{hunterPrivate} in Hunter's office one day several years ago, but has
not been previously published.  The starting point for the discussion was an even simpler model published by the first author \cite{ambroseFirstModel}.
As we will develop in Section \ref{exactEquationsSection}, the exact evolution equations for the vortex sheet with surface tension can be
written as
\begin{equation}\label{schematicEvolutionEquations}
\theta_{t}=\frac{2\pi^{2}}{L^{2}}H(\gamma_{\alpha})+f_{1}\theta_{\alpha}+f_{2},
\qquad
\gamma_{t}=\frac{2\pi\tau}{L}\theta_{\alpha\alpha}+\frac{2\pi^{2}}{L^{2}}H(\gamma\theta_{\alpha})\gamma+f_{1}\gamma_{\alpha}+f_{3}.
\end{equation}
Here, $\theta$ is the tangent angle the interface between the two fluids forms with the horizontal, $L$ is the length of one period of the curve,
$\tau$ is the positive, constant coefficient of surface tension, $\alpha$ is the spatial parameter along the curve which is taken to be proportional
to arclength, $t$ is time, $H$ is the periodic Hilbert transform, and the $f_{i}$ are some functions of the unknowns (which can be explicitly stated).
The second term on the right-hand
side of the $\gamma_{t}$ equation is especially significant, as it is responsible for the Kelvin-Helmholtz instability in the case when $\tau=0;$ that is, 
when $\tau=0$ this second term on the right-hand side of the $\gamma_{t}$ equation causes the evolutionary problem to be elliptic in space-time, but when $\tau>0,$
the problem is instead dispersive.  
Up to a rescaling, the simpler model developed in \cite{ambroseFirstModel} is
\begin{equation}\label{evenSimplerModel}
\theta_{t}=\frac{1}{2}H(\gamma_{\alpha}),
\qquad
\gamma_{t}=\tau\theta_{\alpha\alpha}+\frac{1}{2}\mathbb{P}_{0}\left(\gamma^{2}H(\theta_{\alpha})\right).
\end{equation}
Here, the operator $\mathbb{P}_{0}$ is the projection
which eliminates the mean of a periodic function.  
The model \eqref{evenSimplerModel} retains only three terms from the exact evolution equations: the first terms
on the right-hand side of each of the $\theta_{t}$ and $\gamma_{t}$ equations (although without a factor of $\frac{2\pi}{L}$), 
and a term similar to the second term on the right-hand side of the $\gamma_{t}$ equation.   With the simplified structure, it was possible in \cite{ambroseFirstModel}
to give clear evidence of the formation of isolated singularities.  

While \eqref{evenSimplerModel} has some significant features in common with \eqref{schematicEvolutionEquations}, such as the aforementioned
properties of being elliptic in space-time when $\tau=0$ and being dispersive when $\tau>0,$ there are of course key features left out.
First of all, it is known in some cases that the inclusion of transport terms can inhibit the formation of singularities \cite{lushnikovSilantyevSiegel}.
Second, the full equations of motion
for the vortex sheet with surface tension are a Hamiltonian system \cite{benjaminBridges}, and it is of course theoretically possible that the conserved Hamiltonian
may also inhibit the formation of singularities.  Hunter inquired whether a modification of the simplified model of
\cite{ambroseFirstModel} could be formed so as to maintain Hamiltonian structure.  The first author and Hunter succeeded at forming such a model, and the result is
\eqref{thetaHamiltonianModel}, \eqref{gammaHamiltonianModel} which we develop below and then study numerically.  
For now, we state the model schematically as 
\begin{equation}\label{schematicHamiltonianModel}
\theta_{t}=\frac{1}{2}H(\gamma_{\alpha})+\widetilde{f_{1}}\theta_{\alpha},
\qquad
\gamma_{t}=\tau\theta_{\alpha\alpha}+\frac{1}{2}H(\gamma\theta_{\alpha})\gamma+\widetilde{f_{1}}\gamma_{\alpha}.
\end{equation}
This retains versions of the transport terms with transport speed $f_{1}$ present in
the full equations \eqref{schematicEvolutionEquations}.  Indeed, the transport speed $\widetilde{f_{1}}$ in the model is the leading-order term in the full
transport speeds $f_{1},$ when making a small-scale decomposition in the style of \cite{HLS1}, \cite{HLS2}.  We will see below that including these terms
in this form does make the new model Hamiltonian.

The question of singularity formation in the vortex sheet with surface tension has been studied several times before, and results are mixed or inconclusive.
The numerical work of Hou, Lowengrub, and Shelley \cite{HLS1}, \cite{HLS2} noted blowup only at the time of self-intersection of the interface.  However, 
around the time the curve first overturns, they find a signficant loss of conservation of energy.  They note that this conservation can be recovered with improved
temporal resolution, but this is not studied in detail.  Subsequently, de la Hoz, Fontelos, and Vega made a study of singularity formation using both asymptotics 
and numerics, and found that curvature does not 
blow up before self-intersection \cite{deLaHozEtAl}.  Their numerical simulations used
an implementation of the Hou, Lowengrub, and Shelley numerical method.  Their simulations demonstrate
the maximum curvature reaching a peak proportional to $\frac{1}{\tau}.$ 
However, there is a dearth of information presented about the numerical resolution and energy conservation, and this makes it difficult to determine from their work 
whether the isolated singularity has actually been avoided, or whether some numerical regularization has occurred.  Other studies of the blowup behavior of the
vortex sheet with surface tension have focused on approximate or toy models.  The second author used Moore's approximation to show that in this approximate theory,
isolated curvature singularities still occur \cite{moore}, \cite{siegel}.  As mentioned above, the first author introduced the toy model \eqref{evenSimplerModel} 
inspired by the full equations of motion written in the Hou, Lowengrub, and Shelley way, and gave numerical evidence that the model has isolated singularities not
related to self-intersection of the interface \cite{ambroseFirstModel}.  A related work by Pugh and Shelley studied singularity formation using asymptotic models in a different
geometry, for thin jets \cite{pughShelley}.  

In the present work, we continue this investigation into singular behavior by means of numerical studies of the Hamiltonian model \eqref{schematicHamiltonianModel},
which will be fully specified in Section \ref{HamiltonianModelSection} below.  Our findings are, as in the authors' works \cite{ambroseFirstModel} and \cite{siegel},
that the model develops isolated singularities not related to self-intersection of the interface.

The plan of the paper is as follows.  In Section \ref{exactEquationsSection}, we go over the exact equations of motion for the vortex sheet with surface tension,
and rewrite them in the Hou-Lowengrub-Shelley style.  In Section \ref{HamiltonianModelSection}, we neglect certain terms in the  full equations of motion 
to result in the simplified model which is the main subject of consideration for the rest of the work; this model is \eqref{thetaHamiltonianModel}, 
\eqref{gammaHamiltonianModel}.  We also go over its Hamiltonian structure and local well-posedness theory, and develop some asymptotics of solutions.
In Section \ref{num:sec} we develop and implement a numerical scheme for the model, showing the formation of isolated singularities, and 
characterize the rate of blowup.

\section{The exact equations of motion for the vortex sheet}\label{exactEquationsSection}

Hou, Lowengrub, and Shelley developed a numerical method to solve the initial value problem for the vortex sheet with surface tension, 
with an emphasis on lowering the stiffness requirement imposed by the CFL condition \cite{HLS1}, \cite{HLS2}.  As part of the method,
they describe the interface $(x(\alpha,t),y(\alpha,t))$ as evolving according to
\begin{equation}\label{genericEvolution}
(x,y)_{t}=U\mathbf{\hat{n}}+V\mathbf{\hat{t}},
\end{equation}
with normal velocity $U$ and tangential velocity $V,$ and with the unit tangent and normal vectors given by
\begin{equation}\nonumber
\mathbf{\hat{t}}=\frac{(x_{\alpha},y_{\alpha})}{|(x_{\alpha},y_{\alpha})|},
\qquad
\mathbf{\hat{n}}=\frac{(-y_{\alpha},x_{\alpha})}{|(x_{\alpha},y_{\alpha})|}.
\end{equation}
Then, they observe that only the normal velocity will move the curve, while the tangential velocity instead can be used to
maintain a favorable parameterization of the curve.  In the spatially periodic case,
\begin{equation}\nonumber
x(\alpha+2\pi,t)=x(\alpha,t)+2\pi, \qquad y(\alpha+2\pi,t)=y(\alpha,t),
\end{equation}
for all $\alpha$ and $t,$ a convenient parameterization is a normalized arclength parameterization.  Letting $s_{\alpha}$ be
the arclength element,
\begin{equation}\nonumber
s_{\alpha}^{2}=x_{\alpha}^{2}+y_{\alpha}^{2},
\end{equation}
it evolves according to 
\begin{equation}\nonumber
s_{\alpha t}=V_{\alpha}-\theta_{\alpha}U.
\end{equation}
Here $\theta$ is the tangent angle the curve forms with the horizontal,
\begin{equation}\nonumber
\theta=\arctan\left(\frac{y_{\alpha}}{x_{\alpha}}\right).
\end{equation}
A normalized arclength parameterization will have
\begin{equation}\nonumber
s_{\alpha}=\frac{L(t)}{2\pi}
\end{equation}
at all times, where $L(t)$ is the length of one period of the curve at time $t.$  
Then, $L_{t}$ may be found by integrating $s_{\alpha t}$ over the interval $[0,2\pi],$ finding
\begin{equation}\nonumber
L_{t}=2\pi s_{\alpha t}=\int_{0}^{2\pi}s_{\alpha t}\ \mathrm{d}\alpha=\int_{0}^{2\pi} V_{\alpha}-\theta_{\alpha}U\ \mathrm{d}\alpha
=-\int_{0}^{2\pi}\theta_{\alpha}U\ \mathrm{d}\alpha.
\end{equation}
We may then solve for $V_{\alpha},$ finding
\begin{equation}\label{vAlphaFormula}
V_{\alpha}=\theta_{\alpha}U+s_{\alpha t}=\theta_{\alpha}U+\frac{L_{t}}{2\pi}.
\end{equation}
To solve for $V,$ this may be integrated, with a choice made for the constant of integration (we will make a specific choice below).
The curve $(x,y)$ can be reconstructed by integrating
\begin{equation}\nonumber
(x,y)_{\alpha}=s_{\alpha}(\cos(\theta),\sin(\theta))=\frac{L}{2\pi}(\cos(\theta),\sin(\theta)),
\end{equation}
up to a single point.  The single point, for instance $(x(0,t),y(0,t)),$ can be found by specializing \eqref{genericEvolution} to $\alpha=0$
and integrating with respect to time.

The normal velocity is $U=\mathbf{W}\cdot\mathbf{\hat{n}},$ i.e. $U$ is equal to the normal component of the Birkhoff-Rott integral.  
While the Birkhoff-Rott integral, $\mathbf{W}=(W_{1},W_{2}),$ is a real vector, in the periodic case it is most convenient to express it 
as a complex number.  If we let the complexified curve be given by $z=x+iy,$ then the components of the Birkhoff-Rott integral may be found
through the formula
\begin{equation}\label{birkhoffRottIntegral}
W_{1}-iW_{2}=\frac{1}{4\pi i}\mathrm{PV}\int_{0}^{2\pi}\gamma(\alpha')\cot\left(\frac{1}{2}(z(\alpha)-z(\alpha'))\right)\ \mathrm{d}\alpha'.
\end{equation}
Note that we mentioned reconstructing the curve including needing to evolve a single point, but because of the difference of $z$ inside
the cotangent in the formula for the Birkhoff-Rott integral, this single point does not affect the value of $\mathbf{W}.$

The evolution equation for $\theta$ can be inferred from \eqref{genericEvolution}, and is
\begin{equation}\nonumber
\theta_{t}=\frac{U_{\alpha}+V\theta_{\alpha}}{s_{\alpha}}.
\end{equation}
Using the formula $U=\mathbf{W}\cdot\mathbf{\hat{n}},$ the formula $s_{\alpha}=\frac{L}{2\pi},$ 
and the geometric identity $\mathbf{\hat{n}}_{\alpha}=-\theta_{\alpha}\mathbf{\hat{t}},$ this can be rewritten as
\begin{equation}\label{expandedThetaEvolution}
\theta_{t}=\frac{2\pi}{L}\mathbf{W}_{\alpha}\cdot\mathbf{\hat{n}}+\frac{2\pi}{L}(V-\mathbf{W}\cdot\mathbf{\hat{t}})\theta_{\alpha}.
\end{equation}
The evolution equation for $\gamma,$ the vortex sheet strength, can be derived from the Bernoulli equation for the velocity potential in each
fluid region, as in \cite{BMO} (see also the appendix of \cite{CPAM}).  As given in \cite{SIMA} for the density-matched case and using $s_{\alpha}=\frac{L}{2\pi},$ 
this is
\begin{multline}\label{firstGammaT}
\gamma_{t}=\frac{2\pi\tau}{L}\theta_{\alpha\alpha}+\left(\frac{2\pi}{L}(V-\mathbf{W}\cdot\mathbf{\hat{t}})\gamma)\right)_{\alpha}
\\
=\frac{2\pi\tau}{L}\theta_{\alpha\alpha}+\frac{2\pi}{L}(V-\mathbf{W}\cdot\mathbf{\hat{t}})_{\alpha}\gamma
+\frac{2\pi}{L}(V-\mathbf{W}\cdot\mathbf{\hat{t}})\gamma_{\alpha}.
\end{multline}
Here, $\tau>0$ is the constant coefficient of surface tension.  We can expand this further by using the formula for $V_{\alpha},$
and using the geometric identity $\mathbf{\hat{t}}_{\alpha}=\theta_{\alpha}\mathbf{\hat{n}}.$  These considerations give
\begin{equation}\nonumber
(V-\mathbf{W}\cdot\mathbf{\hat{t}})_{\alpha}=V_{\alpha}-\mathbf{W}_{\alpha}\cdot\mathbf{\hat{t}}-\theta_{\alpha}U=\frac{L_{t}}{2\pi}-\mathbf{W}_{\alpha}\cdot\mathbf{\hat{t}}.
\end{equation}
Since the left-hand side is the derivative of a periodic function it must have mean zero; therefore, letting $\mathbb{P}_{0}$ be the projection which removes the mean
of a periodic function, and letting $\partial_{\alpha}^{-1}$ be the periodic anti-derivative acting on mean-zero functions and which returns a mean-zero function, we
can express this as
\begin{equation}\label{differenceTangentialVelocities}
V-\mathbf{W}\cdot\mathbf{\hat{t}}=-\partial_{\alpha}^{-1}\mathbb{P}_{0}(\mathbf{W}_{\alpha}\cdot\mathbf{\hat{t}}),
\qquad
(V-\mathbf{W}\cdot\mathbf{\hat{t}})_{\alpha}=-\mathbb{P}_{0}(\mathbf{W}_{\alpha}\cdot\mathbf{\hat{t}}).
\end{equation}
(There was a degree of freedom previously in defining $V,$ as its mean was free to be set; we have just used this degree of freedom to set the mean of $V$ equal 
to the mean of $\mathbf{W}\cdot\mathbf{\hat{t}}.$)
Using this in \eqref{firstGammaT}, we find
\begin{equation}\label{farAlongGammaT}
\gamma_{t}=\frac{2\pi\tau}{L}\theta_{\alpha\alpha}-\frac{2\pi}{L}\left(\mathbb{P}_{0}(\mathbf{W}_{\alpha}\cdot\mathbf{\hat{t}})\right)\gamma
-\frac{2\pi}{L}\left(\partial_{\alpha}^{-1}\mathbb{P}_{0}(\mathbf{W}_{\alpha}\cdot\mathbf{\hat{t}})\right)\gamma_{\alpha}.
\end{equation}

To further understand both the $\theta_{t}$ and $\gamma_{t}$ evolution equations, we next need a useful way to understand $\mathbf{W}_{\alpha}.$
The useful approximation is through the Taylor expansion of the cotangent kernel.  Indeed, for $z(\alpha)$ near $z(\alpha'),$ we have
\begin{equation}\label{cotangentApproximation}
\cot\left(\frac{1}{2}(z(\alpha)-z(\alpha'))\right)\approx\frac{2}{z_{\alpha}(\alpha')(\alpha-\alpha')}\approx\frac{1}{z_{\alpha}(\alpha')}\cot\left(\frac{1}{2}(\alpha-\alpha')\right).
\end{equation}
More precisely, based on this approximation \eqref{cotangentApproximation} we introduce the operator $\mathcal{K}[z],$ 
\begin{multline}\nonumber
\mathcal{K}[z]f(\alpha')=
\\
\frac{1}{4\pi i}\int_{0}^{2\pi}f(\alpha')\left[\cot\left(\frac{1}{2}(z(\alpha)-z(\alpha'))\right)-\frac{1}{z_{\alpha}(\alpha')}\cot\left(\frac{1}{2}(\alpha-\alpha')\right)\right]
\ \mathrm{d}\alpha.
\end{multline}
This operator $\mathcal{K}$ is known to be a smoothing operator acting on $f$ \cite{SIMA}, \cite{BHL}.
Then, the Birkhoff-Rott integral may be expressed as
\begin{equation}\nonumber
W_{1}-iW_{2}=\frac{1}{4\pi i}\mathrm{PV}\int_{0}^{2\pi}\frac{\gamma(\alpha')}{z_{\alpha}(\alpha')}\cot\left(\frac{1}{2}(\alpha-\alpha')\right)\ \mathrm{d}\alpha'
\\
+\mathcal{K}[z]\gamma.
\end{equation}
Recall that the periodic Hilbert transform of a function, $f,$ is defined as the singular integral
\begin{equation}\nonumber
Hf(\alpha)=\frac{1}{2\pi}\mathrm{PV}\int_{0}^{2\pi}f(\alpha')\cot\left(\frac{1}{2}(\alpha-\alpha')\right)\ \mathrm{d}\alpha'.
\end{equation}
We can therefore write the Birkhoff-Rott integral as
\begin{equation}\nonumber
W_{1}-iW_{2}= \frac{1}{2i}H\left(\frac{\gamma}{z_{\alpha}}\right)+\mathcal{K}[z]\gamma=\frac{1}{2is_{\alpha}^{2}}H(\gamma z_{\alpha}^{*})+\mathcal{K}[z]\gamma,
\end{equation}
where the star denotes complex conjugation.  Taking the derivative with respect to $\alpha,$ we get
\begin{equation}\nonumber
W_{1\alpha}-iW_{2\alpha}=\frac{1}{2is_{\alpha}^{2}}H(\gamma_{\alpha}z_{\alpha}^{*})+\frac{1}{2is_{\alpha}^{2}}H(\gamma z_{\alpha\alpha}^{*})
+(\mathcal{K}[z]\gamma)_{\alpha}.
\end{equation}
To use this when taking the normal and tangential parts, we note that for two real two-dimensional vectors $(a_{1},a_{2})$ and $(b_{1},b_{2}),$
their dot product is
\begin{equation}\nonumber
(a_{1},a_{2})\cdot(b_{1},b_{2})=\mathrm{Re}((a_{1}+ia_{2})(b_{1}-ib_{2}))=\mathrm{Re}((a_{1}-ia_{2})(b_{1}+ib_{2})).
\end{equation}
The normal vector, $\mathbf{\hat{n}},$ has as its complexification $iz_{\alpha}/s_{\alpha},$ while the tangent vector, $\mathbf{\hat{t}},$ has as its
complexification $z_{\alpha}/s_{\alpha}.$  We can then infer the following formulas:
\begin{equation}\label{complexGeometricIdentitiesFirstDerivative}
\mathrm{Re}\left(\frac{z_{\alpha}z_{\alpha}^{*}}{s_{\alpha}^{2}}\right)=\mathbf{\hat{t}}\cdot\mathbf{\hat{t}}=1,
\qquad
\mathrm{Re}\left(\frac{iz_{\alpha}z_{\alpha}^{*}}{s_{\alpha}^{2}}\right)=\mathbf{\hat{t}}\cdot\mathbf{\hat{n}}=0,
\end{equation}
\begin{equation}\label{complexGeometricIdentitiesSecondDerivative}
\mathrm{Re}\left(\frac{z_{\alpha}z_{\alpha\alpha}^{*}}{s_{\alpha}^{2}}\right)=\mathbf{\hat{t}}_{\alpha}\cdot\mathbf{\hat{t}}=0,
\qquad
\mathrm{Re}\left(\frac{iz_{\alpha}z_{\alpha\alpha}^{*}}{s_{\alpha}^{2}}\right)=\mathbf{\hat{t}}_{\alpha}\cdot\mathbf{\hat{n}}=\theta_{\alpha}.
\end{equation}
We also introduce the operator $\Phi:\mathbb{C}\rightarrow\mathbb{R}^{2},$ to be $\Phi(a+ib)=(a,b).$
In taking the inner product $\mathbf{W}_{\alpha}\cdot\mathbf{\hat{n}},$ we find
\begin{equation}\nonumber
\mathbf{W}_{\alpha}\cdot\mathbf{\hat{n}}= \frac{1}{2s_{\alpha}^{3}}\mathrm{Re}\left(H(\gamma_{\alpha}z_{\alpha}^{*})z_{\alpha}\right)
+\frac{1}{2s_{\alpha}^{3}}\mathrm{Re}\left(H(\gamma z_{\alpha\alpha}^{*})z_{\alpha}\right)+\Phi((\mathcal{K}[z]\gamma)_{\alpha})\cdot\mathbf{\hat{n}}.
\end{equation}
At this stage, the formulas \eqref{complexGeometricIdentitiesFirstDerivative} and \eqref{complexGeometricIdentitiesSecondDerivative} do not apply yet.  
First, we introduce the commutator of the Hilbert transform
with multiplication by a function.  For functions $f$ and $g,$ this commutator is
\begin{equation}\nonumber
[H,f]g=H(fg)-fH(g).
\end{equation}
Viewed as operators acting on the function $g,$ as long as the function $f$ has sufficient smoothness, such commutators are known to have smoothing properties
\cite{SIMA}, \cite{BHL}, \cite{JDDE3}.  Using such a commutator operator, we can express $\mathbf{W}_{\alpha}\cdot\mathbf{\hat{n}}$ as
\begin{multline}\nonumber
\mathbf{W}_{\alpha}\cdot\mathbf{\hat{n}}=\frac{1}{2s_{\alpha}^{3}}\mathrm{Re}\left(H(\gamma_{\alpha}z_{\alpha}^{*}z_{\alpha})\right)
-\frac{1}{2s_{\alpha}^{3}}\mathrm{Re}\left([H,z_{\alpha}]\gamma_{\alpha}z_{\alpha}^{*}\right)
\\
+\frac{1}{2s_{\alpha}^{3}}\mathrm{Re}\left(H(\gamma z_{\alpha\alpha}^{*}z_{\alpha})\right)
-\frac{1}{2s_{\alpha}^{3}}\mathrm{Re}\left([H,z_{\alpha}]\gamma z_{\alpha\alpha}^{*}\right)
+\Phi((\mathcal{K}[z]\gamma)_{\alpha})\cdot\mathbf{\hat{n}}.
\end{multline}
We are now in a position to use the identities \eqref{complexGeometricIdentitiesFirstDerivative} and \eqref{complexGeometricIdentitiesSecondDerivative}, and this yields
the expression
\begin{equation}\nonumber
\mathbf{W}_{\alpha}\cdot\mathbf{\hat{n}}=\frac{\pi}{L}H(\gamma_{\alpha})+m^{n},
\end{equation} 
where the collection of smoother terms, $m^{n},$ is given by
\begin{equation}\nonumber
m^{n}=-\frac{1}{2s_{\alpha}^{3}}\mathrm{Re}\left([H,z_{\alpha}]\gamma_{\alpha}z_{\alpha}^{*}\right)
-\frac{1}{2s_{\alpha}^{3}}\mathrm{Re}\left([H,z_{\alpha}]\gamma z_{\alpha\alpha}^{*}\right)
+\Phi((\mathcal{K}[z]\gamma)_{\alpha})\cdot\mathbf{\hat{n}}.
\end{equation}
Carrying out the same calculations for $\mathbf{W}_{\alpha}\cdot\mathbf{\hat{t}}$ yields a similar expression,
\begin{equation}\nonumber
\mathbf{W}_{\alpha}\cdot\mathbf{\hat{t}}=-\frac{\pi}{L}H(\gamma\theta_{\alpha})+m^{t},
\end{equation}
where the collection of smoother terms, $m^{t},$ is given by
\begin{equation}\nonumber
m^{t}=\frac{1}{2s_{\alpha}^{3}}\mathrm{Re}\left([H,iz_{\alpha}]\gamma_{\alpha}z_{\alpha}^{*}\right)
+\frac{1}{2s_{\alpha}^{3}}\mathrm{Re}\left([H,iz_{\alpha}]\gamma z_{\alpha\alpha}^{*}\right)
+\Phi((\mathcal{K}[z]\gamma)_{\alpha})\cdot\mathbf{\hat{t}}.
\end{equation}

We then can use these expressions for $\mathbf{W}_{\alpha}\cdot\mathbf{\hat{n}}$ and $\mathbf{W}_{\alpha}\cdot\mathbf{\hat{t}},$ 
as well as the expression for $V-\mathbf{W}\cdot\mathbf{\hat{t}}$ in \eqref{differenceTangentialVelocities}, to rewrite \eqref{expandedThetaEvolution} as
\begin{equation}\label{finalExactThetaEvolution}
\theta_{t}=\frac{2\pi^{2}}{L^{2}}H(\gamma_{\alpha})+\frac{2\pi^{2}}{L^{2}}\left(\partial_{\alpha}^{-1}H(\gamma\theta_{\alpha})\right)\theta_{\alpha}
+\frac{2\pi}{L}m^{n}-\frac{2\pi}{L}\left(\partial_{\alpha}^{-1}\mathbb{P}_{0}(m^{t})\right)\theta_{\alpha}.
\end{equation}
We similarly rewrite \eqref{farAlongGammaT} as
\begin{multline}\label{finalExactGammaEvolution}
\gamma_{t}=\frac{2\pi\tau}{L}\theta_{\alpha\alpha}
+\frac{2\pi^{2}}{L^{2}}H(\gamma\theta_{\alpha})\gamma
+\frac{2\pi^{2}}{L^{2}}\left(\partial_{\alpha}^{-1}H(\gamma\theta_{\alpha})\right)\gamma_{\alpha}
\\
-\frac{2\pi}{L}\mathbb{P}_{0}(m^{t})\gamma-\frac{2\pi}{L}\left(\partial_{\alpha}^{-1}\mathbb{P}_{0}(m^{t})\right)\gamma_{\alpha}.
\end{multline}
We have used here that $\mathbb{P}_{0}H=H,$ since the mean of the Hilbert transform of a periodic function is equal to zero.

\section{The model equation}\label{HamiltonianModelSection}

We form the model system by neglecting terms in \eqref{finalExactThetaEvolution} and \eqref{finalExactGammaEvolution},
specifically setting $m^{n}=m^{t}=0$ and eliminating factors of $\frac{2\pi}{L}.$
The resulting model is
\begin{equation}\label{thetaHamiltonianModel}
\theta_{t}=\frac{1}{2}H(\gamma_{\alpha})+\frac{1}{2}\left(\partial_{\alpha}^{-1}H(\gamma\theta_{\alpha})\right)\theta_{\alpha},
\end{equation}
\begin{equation}\label{gammaHamiltonianModel}
\gamma_{t}=\tau\theta_{\alpha\alpha}+\frac{1}{2}H(\gamma\theta_{\alpha})\gamma+\frac{1}{2}\left(\partial_{\alpha}^{-1}H(\gamma\theta_{\alpha})\right)\gamma_{\alpha}.
\end{equation}
This is a Hamiltonian model (unlike the even simpler model proposed in \cite{ambroseFirstModel}).  The Hamiltonian is
\begin{equation}\label{theHamiltonian}
\mathcal{H}(\theta,\gamma)=\frac{1}{4}\int_{\mathbb{T}}\gamma H(\gamma_{\alpha})+(\gamma\theta_{\alpha})\partial_{\alpha}^{-1}H(\gamma\theta_{\alpha})
+2\tau\theta_{\alpha}^{2}\ \mathrm{d}\alpha.
\end{equation}
Then we have
\begin{equation}\nonumber
\theta_{t}=\frac{\delta\mathcal{H}}{\delta\gamma},\quad \gamma_{t}=-\frac{\delta\mathcal{H}}{\delta\theta},
\end{equation}
and as is always the case for Hamiltonian systems, then,
\begin{equation}\nonumber
\frac{d\mathcal{H}}{dt}=0
\end{equation}

We do not prove the short-time well-posedness of the initial value problem for the model system \eqref{thetaHamiltonianModel}, \eqref{gammaHamiltonianModel},
but it follows from versions of the same arguments in \cite{SIMA} for the full equations of motion, or the arguments in \cite{ambroseCambridgeLectureNotes} 
for the even more simplified model \eqref{evenSimplerModel}.
\begin{theorem}
Let $s>2$ be given.  Let $\theta_{0}\in H^{s}(\mathbb{T})$ and $\gamma_{0}\in H^{s-1/2}(\mathbb{T})$ be given.  There exists $T>0$ 
and $(\theta,\gamma)\in C([0,T];H^{s}(\mathbb{T}))\times C([0,T];H^{s-1/2}(\mathbb{T}))$ such that $\theta$ and $\gamma$ solve
\eqref{thetaHamiltonianModel}, \eqref{gammaHamiltonianModel} with initial data $\theta_{0}$ and $\gamma_{0},$ respectively.  The solution
is unique and depends continuously upon the initial data.  Throughout the interval $[0,T],$ we have $\mathcal{H}(\theta,\gamma)=\mathcal{H}(\theta_{0},\gamma_{0}).$
\end{theorem}

As is the case for the full equations, unfortunately the Hamiltonian is indefinite rather than being positive definite.  While it is indeed conserved, it does not give
control over any norm.  We can write $\mathcal{H}$ in terms of norms as
\begin{equation}\nonumber
\mathcal{H}(\theta,\gamma)=\frac{1}{4}\|\gamma\|_{\dot{H}^{1/2}(\mathbb{T})}^{2}-\frac{1}{4}\|H(\gamma\theta_{\alpha})\|_{\dot{H}^{-1/2}}^{2}
+\frac{\tau}{2}\|\theta\|_{\dot{H}^{1}(\mathbb{T})}^{2}.
\end{equation}
With the minus sign on the middle term, there is no bound available for norms of solutions from this conserved quantity alone.

De la Hoz, Fontelos, and Vega identify three asymptotic regimes in the
evolution of vortex sheets with small surface tension. We may understand
analogous regimes for the model by taking $\tau=\varepsilon$ and considering this to be small.
In the first regime, the behavior is taken to be as in the zero surface tension case, so that 
the evolution begins to approach a Moore singularity
at a critical time $t_c$. Consider the linearized equation
\begin{equation}\nonumber
\eta_{tt}=\frac{\varepsilon}{2}H(\eta_{\alpha\alpha\alpha})
-\frac{1}{4}\gamma_{*}^{2}\eta_{\alpha\alpha},
\end{equation}
where $\gamma_*$ is a nonzero local value of the vortex sheet strength.
(This is the linearization that arises either from the full equations of motion or
the model \eqref{thetaHamiltonianModel}, \eqref{gammaHamiltonianModel},
linearizing about the base state $(0,\gamma_{*}).$)
Using the Moore scaling in which the curvature is of order
$(t_c-t)^{-1/2}$ and the spatial scale is of order $t_c-t$, we find that
the capillary term becomes comparable to the other terms when $t_c-t$
is of order $\varepsilon$. This brings on the second regime, in which the
curvature is initially of order $\varepsilon^{-1/2}$, the characteristic
spatial scale is of order $\varepsilon$, and surface tension must be retained
in the linearized equation. The curvature continues to grow exponentially
in the rescaled time $\frac{t-t_c}{\varepsilon}$. This approximation remains
appropriate until the curvature becomes of order $\varepsilon^{-1}$, at
which point the nonlinear terms become comparable to the linear terms.
This brings on the third regime, in which a fully nonlinear rescaled
system governs the evolution. De la Hoz, Fontelos, and Vega derive such
a system for the vortex sheet equations but do not attempt to solve it; instead,
they switch to studying the full equations of motion by the Hou, Lowengrub, and
Shelley numerical method.  This third-stage nonlinear system of de La Hoz, Fontelos,
and Vega with which they did not engage further is in fact quite similar to the model \eqref{thetaHamiltonianModel}, \eqref{gammaHamiltonianModel}.
We will show that our model does exhibit numerical blowup, and as we will see, this blowup does not follow the Moore scaling.

\section{Numerical simulations}
\label{num:sec}

In this section we first give the details of our numerical method, and then show the results of simulations.
The simulations show formation of isolated singularities similar to those found in \cite{ambroseFirstModel}.

\subsection{Numerical method}
\label{num:method}

We solve the model equations \eqref{thetaHamiltonianModel}, \eqref{gammaHamiltonianModel}
on the periodic interval $\alpha\in[0,2\pi).$  We will frequently discuss behavior of curvature, which is given by $\kappa=\theta_\alpha$.
We will also frequently denote the transport speed by $\Phi=\partial_{\alpha}^{-1}H(\gamma\theta_{\alpha}).$

All functions are discretized at $N$ equally spaced points in $[0,2\pi)$, and
derivatives, the Hilbert transform, and the inverse derivative are evaluated by wavenumber multiplication in 
Fourier space.   In particular, $\partial_\alpha$ and $H$ multiply the $k$th Fourier coefficient by $ik$ and
$-i\,\mathrm{sgn}(k)$, respectively, while $\partial_\alpha^{-1}$ divides it by $ik$ for $k\neq0$ and
sets the $k=0$ coefficient (the mean) to zero.  Thus $H\partial_\alpha = |D|$ and $\Phi = -|D|^{-1}(\gamma\theta_\alpha)$, where $|D|$ is the Fourier multiplier with symbol $|k|$.  In each of these operations the Nyquist mode ($k=N/2$) is set to zero.  We use a pseudo-spectral discretization, in which nonlinear products are formed pointwise in physical
space, and aliasing errors are controlled by the filtering described below.

In Fourier space, the system \eqref{thetaHamiltonianModel}, \eqref{gammaHamiltonianModel} reads
\begin{equation}
\label{num:linear}
\frac{d}{dt}
\begin{pmatrix} \hat\theta_k \\ \hat\gamma_k \end{pmatrix}
=
\begin{pmatrix} 0 & \tfrac12|k| \\ -\tau k^2 & 0 \end{pmatrix}
\begin{pmatrix} \hat\theta_k \\ \hat\gamma_k \end{pmatrix}
+
\begin{pmatrix} \hat{\mathcal N}_{1k} \\ \hat{\mathcal N}_{2k} \end{pmatrix},
\end{equation}
or, compactly, $\dot{\hat u}_k = L_k\hat u_k + \hat{\mathcal N}_k$, with $\hat u_k = (\hat\theta_k,\hat\gamma_k)^T$,
$\hat{\mathcal N}_k = (\hat{\mathcal N}_{1k},\hat{\mathcal N}_{2k})^T$ and $L_k$ the $2\times2$ matrix above.
Here $\hat{\mathcal N}_{1k}$ and $\hat{\mathcal N}_{2k}$ are the $k$th Fourier coefficients of the
nonlinear terms
\begin{equation}
\label{num:nonlin}
\mathcal N_1 = \tfrac12 \Phi\,\theta_\alpha, \qquad
\mathcal N_2 = \tfrac12\gamma\, H(\gamma\theta_\alpha) + \tfrac12 \Phi\,\gamma_\alpha ,
\end{equation}
which are computed pointwise in physical space and then transformed.

The linear term $L_k\hat u_k$ in \eqref{num:linear} is stiff, since the eigenvalues of $L_k$ are
$\pm i\omega_k$ with $\omega_k^2=\tfrac12\tau|k|^3$, so an explicit scheme would require
$\Delta t = O(N^{-3/2})$. We therefore treat it implicitly and the nonlinear term
$\hat{\mathcal N}_k$ explicitly, using the fourth-order implicit-explicit scheme
SBDF4 \cite{AscherRuuthWetton1995}:
\begin{multline}\label{num:sbdf4}
\tfrac{25}{12}\hat u_k^{n+1} - 4\hat u_k^{n} + 3\hat u_k^{n-1} - \tfrac43 \hat u_k^{n-2} + \tfrac14 \hat u_k^{n-3}
 = \Delta t\, L_k \hat u_k^{n+1}
\\ 
+ \Delta t\left(4\hat{\mathcal N}_k^{n} - 6\hat{\mathcal N}_k^{n-1} + 4\hat{\mathcal N}_k^{n-2} - \hat{\mathcal N}_k^{n-3}\right),
\end{multline}
where the superscript $n$ denotes evaluation at $t_n = n\Delta t$.
   Since the linear term does not couple different wavenumbers,
the implicit step reduces to a $2\times2$ linear
system for each mode, which we solve in closed form.
The three starting values are computed with an
integrating-factor  fourth-order Runge-Kutta method \cite{Lawson1967}.
The scheme is therefore fourth order from the first step, and the implicit treatment of the
linear terms removes the stability restriction that surface tension would otherwise impose on
$\Delta t$. 
After every step each Fourier coefficient of $\theta$ and $\gamma$ is multiplied by
$\exp\!\big(-10\,(|k|/(N/2))^{25}\big)$, a high-order dealiasing filter that damps only the highest wavenumbers \cite{HLS1},
and coefficients with magnitude below $10^{-14}$  are set to
zero \cite{Krasny1986}.
Convergence tests solving \eqref{num:linear} over a short time with this filter switched off confirm the fourth-order
accuracy. 

We monitor the numerical error through the conserved quantities of \eqref{thetaHamiltonianModel}, \eqref{gammaHamiltonianModel}.
In addition to the conserved Hamiltonian $\mathcal{H}$ as in \eqref{theHamiltonian}, the system
also conserves the momentum $P=\int\gamma\theta_\alpha\,d\alpha$ and the circulation
$M=\int\gamma\,d\alpha$. All three are computed spectrally after every step. Since $\mathcal{H}$ is exactly
conserved by the evolution, we use  its drift to  measure the total numerical error, and a run is stopped at
the last step for which $|\mathcal{H}-\mathcal{H}_0|/|\mathcal{H}_0|\le10^{-6},$ 
with $\mathcal{H}_{0}$ being the initial value of the Hamiltonian.

The solution appears to develop a finite-time singularity at $\alpha_0=\pi/2$ (and, by symmetry,
at $3\pi/2$). The vortex sheet strength $\gamma$ develops a spike there, while $\kappa$, which is odd
about $\pi/2$, develops two opposite-signed peaks at $\pi/2\pm\delta(t)$ that approach each other.
The height of the peaks in curvature, $\kappa_{\max}=\max_\alpha|\kappa|,$ and their position 
are located to sub-grid accuracy by local
polynomial interpolation about the discrete maximum of $|\kappa|$. 
We can quantify the blowup as being self-similar, and to this end,
we measure two amplitudes and two length scales near $\alpha=\pi/2$: the amplitude
$A_\gamma=|\gamma(\pi/2)|$ of the $\gamma$ spike, the peak curvature $\kappa_{\max}$, the offset
$\delta$ from $\alpha=\pi/2$, and  $w_\kappa$,  the
distance from the peak curvature to the point  where $|\kappa|$ has
fallen to $\kappa_{\max}/2$.

\subsection{Similarity exponents}
\label{num:exponents}

To analyze the self-similar blowup, we write $T=t_c-t$ for the time remaining until the singularity and seek
a similarity solution, valid in a space-time neighborhood of $(\alpha,t)=(\alpha_0,t_c)$, of the form
\begin{equation}
\label{num:ansatz}
\gamma \sim T^{-\beta} f(\xi), \qquad \kappa \sim T^{-p} g(\xi), \qquad \xi = \frac{\alpha - \alpha_0}{T^{\nu}} .
\end{equation}Each $\alpha$-derivative then contributes a factor $T^{-\nu}$ and $|D|^{-1}$ a factor $T^{\nu}$, so the
variation of $\theta$ across the inner region where $|\xi| \lesssim 1$  is $O(T^{\nu-p})$ and $\Phi = O(T^{\nu-\beta-p})$. We
consider singularities in which the interface turns through a bounded angle across the inner region
(which assumes there is no roll-up into a spiral, consistent with the simulations), and this requires $p\le\nu$.

\begin{table}[htbp]
\centering
\caption{Sizes of various terms under the ansatz \eqref{num:ansatz}.}
\label{num:tab:terms}
\vspace{.1in}
\begin{tabular}{ll}
\toprule
term & size \\
\midrule
$\theta_t$ & $T^{\nu-p-1}$ \\
$H(\gamma_\alpha)$ & $T^{-\beta-\nu}$ \\
$\Phi\theta_\alpha$ & $T^{-\beta-2p+\nu}$ \\
$\gamma_t$ & $T^{-\beta-1}$ \\
$\tau\theta_{\alpha\alpha}$ & $T^{-p-\nu}$ \\
$\gamma H(\gamma\theta_\alpha)$, \ $\Phi\gamma_\alpha$ & $T^{-2\beta-p}$ \\
\bottomrule
\end{tabular}
\end{table}
\noindent
The time derivatives include the contribution of the similarity variable,
$\xi_t=\nu\xi/T$, so for example $\gamma_t \sim T^{-\beta-1}\big(\beta f + \nu\xi f'\big)$.

The similarity exponents are determined by balancing the terms in the evolution equations \eqref{thetaHamiltonianModel}, \eqref{gammaHamiltonianModel}.  
Balancing $\gamma_t$ against the nonlinear terms gives
$-\beta-1 = -2\beta-p$, i.e.,
\begin{equation}
\label{num:b1}
\beta = 1 - p .
\end{equation}
The term $H(\gamma_\alpha)$ must be balanced by $\theta_t$.  If
instead $\theta_t$ balanced $(H\Phi)\theta_\alpha$, then \eqref{num:b1} would make $H(\gamma_\alpha)$
dominate, which is inconsistent. Thus $\nu - p - 1 = -\beta - \nu$, and with \eqref{num:b1},
\begin{equation}
\label{num:b2}
p = \nu, \qquad \beta + \nu = 1 .
\end{equation}
This implies that the product of the amplitude of $\kappa$ and the width of the growth region stays fixed, and  $\theta$ turns through a fixed angle across the inner
region, consistent with $\theta$ remaining bounded.
The term $\tau\theta_{\alpha\alpha} = O(T^{-2\nu})$ is negligible compared
with the others, which are $O(T^{\nu-2})$, only if $\nu<2/3$. It enters the leading-order balance when
\begin{equation}
\label{num:exps}
\nu = p = \tfrac23, \qquad \beta = \tfrac13 .
\end{equation}
The inner region contributes $O(T^{-\nu})$ to the surface energy
$\tfrac{\tau}{2}\int\kappa^2$ in \eqref{theHamiltonian}, and $O(T^{-2\beta})$ to the kinetic and quartic
terms. For $\mathcal{H}$ to stay constant, the growing (positive) surface energy must be offset by the
(negative) quartic term, so $2\beta=\nu$. With $\beta+\nu=1$ this again gives \eqref{num:exps}.

The prediction is therefore
\[
\gamma \sim T^{-1/3}, \qquad \kappa \sim T^{-2/3}, \qquad \text{width} \sim T^{2/3},
\]
where the width is the extent of the region in $\alpha$ in which $\xi=O(1)$, i.e.,
$|\alpha-\alpha_0| = O(T^{2/3})$.
If surface tension were not present, \eqref{num:b1}-\eqref{num:b2} would leave a one-parameter
family $\beta = 1-\nu$ with $\nu<2/3$, a self-similar solution of the second kind whose exponents would
have to be determined numerically.

\subsection{Numerical results}
\label{num:results}

We take $\tau=0.025$, $\theta(\alpha,0)=0$ and $\gamma(\alpha,0)=-0.8\sin\alpha$, and present  results from  three successively refined runs,
each with twice the resolution and half the time step of the previous one (Table \ref{num:tab:runs}).
Each run ends at the last step that meets the energy tolerance. 
Unless stated
otherwise, the results we present are from run  A.

\begin{table}[htbp]
\centering
\caption{Simulations of  \eqref{thetaHamiltonianModel}, \eqref{gammaHamiltonianModel} with $\tau=0.025$, $\gamma(\alpha,0)=-0.8\sin\alpha$,
$\theta(\alpha,0)=0$. The last column gives $\kappa_{max}$ at the last step with $|\mathcal{H}-\mathcal{H}_0|/|\mathcal{H}_0|\le10^{-6}$; $T$ is
computed with $t_c=2.4755$.}
\label{num:tab:runs}
\vspace{.1in}
\begin{tabular}{lcccc}
\toprule
run & $N$ & $\Delta t$ & end of trusted data & $\kappa_{\max}$ \\
\midrule
A & $131072$ & $2.5\times10^{-5}$ & $t=2.4733$ \ ($T\approx0.0022$) & $249.3$ \\
B & $65536$  & $5\times10^{-5}$   & $t=2.4715$ \ ($T\approx0.0040$) & $160.6$ \\
C & $32768$  & $10^{-4}$          & $t=2.4681$ \ ($T\approx0.0074$) & $100.0$ \\
\bottomrule
\end{tabular}
\end{table}

\begin{figure}[htbp]
\centering
\includegraphics[width=\textwidth]{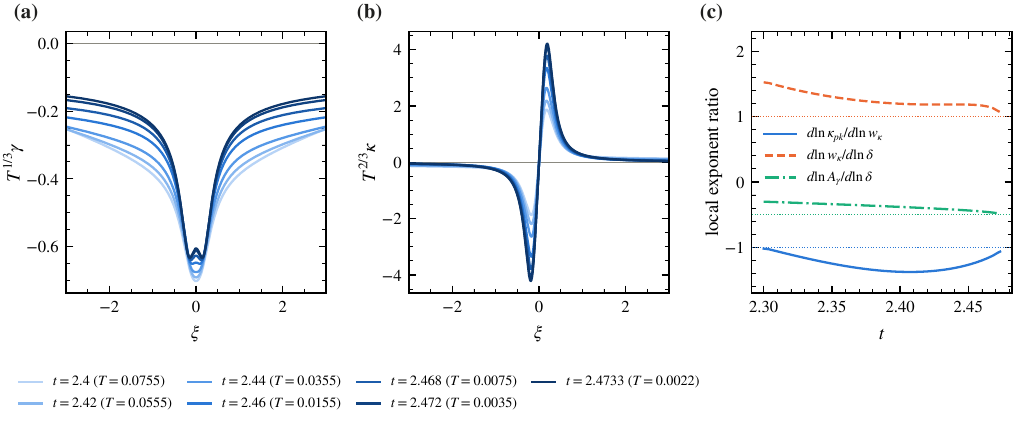}
\caption{Similarity structure near the singularity, run A ($N=131072$, $\Delta t=2.5\times10^{-5}$,
$\tau=0.025$). (a) $T^{1/3}\gamma$ and (b) $T^{2/3}\kappa$ against $\xi=(\alpha-\pi/2)/T^{2/3}$, with
$T=t_c-t$ and $t_c=2.4755$, at the seven times listed (light to dark). (c) Local ratios of computed quantities that approximate the similarity
exponents without requiring $t_c$; dotted lines mark the predicted limits
$-p/\nu=-1$, $\nu/\nu=1$ (ratio of two distinct width measures, $w_\kappa$ and $\delta$, which are both
proportional to $ T^\nu$) and $-\beta/\nu=-1/2$.}
\label{num:fig:sim}
\end{figure}

Fitting power laws in $T$ directly is difficult, because the fitted exponents depend sensitively on
the unknown $t_c$. Plotting one measured scale against another on log-log axes, however, eliminates
$T$, and the local slope gives the ratio of the corresponding similarity exponents, independently of $t_c$.
In Table \ref{num:tab:ratios} and Figure \ref{num:fig:sim}(c), three such ratios are plotted, which all approach the predicted
values as the data extend closer to $t_c$. The measured $\beta/\nu \approx 1/2$, combined with
$\beta+\nu=1$ from \eqref{num:b2}, gives $\beta \approx 1/3$ and $\nu \approx 2/3$, and hence $p=\nu \approx 2/3$, which are consistent with 
the similarity exponents \eqref{num:exps}. Because these ratios do not involve $t_c$, they are the most robust evidence for
these exponents.

\begin{table}[htbp]
\centering
\caption{Local ratios of computed quantities from run A that approximate the
similarity exponents without requiring $t_c$.}
\vspace{.1in}
\label{num:tab:ratios}
\begin{tabular}{lccccc}
\toprule
ratio & $t=2.40$ & $t=2.46$ & $t=2.472$ & $t=2.4733$ & prediction \\
\midrule
$d\ln\kappa_{max}/d\ln w_\kappa$ & $-1.38$ & $-1.20$ & $-1.08$ & $-1.07$ & $-p/\nu = -1$ \\
$d\ln w_\kappa/d\ln\delta$      & $1.20$  & $1.17$  & $1.08$  & $1.07$  & $1$ \\
$d\ln A_\gamma/d\ln\delta$      & $-0.38$ & $-0.45$ & $-0.48$ & $-0.49$ & $-\beta/\nu = -1/2$ \\
\bottomrule
\end{tabular}
\end{table}

If \eqref{num:exps} holds, then $\delta^{3/2}$, $w_\kappa^{3/2}$,
$\kappa_{max}^{-3/2}$ and $A_\gamma^{-3}$ are linear in $t$ and vanish at $t_c$. Linear extrapolation of
each over  the 
window, $t\in[2.47, 2.4733]$, gives the estimates for $t_c$ of  $2.47560$, $2.47542$, $2.47525$ and $2.47570$. Taking their mean and half the spread of the
estimates as the uncertainty, we obtain
\[
t_c = 2.4755 \pm 0.0002 .
\]

With $t_c=2.4755$, Figure~\ref{num:fig:sim}(a,b) shows that the rescaled
profiles $T^{1/3}\gamma$ and $T^{2/3}\kappa$ each collapse onto a single curve
for $|\xi|\lesssim1$. These curves are numerical approximations to the
similarity profiles $f(\xi)$ and $g(\xi)$ in (\ref{num:ansatz}).
The curvature peaks remain at nearly fixed $\xi\approx\pm0.18$, confirming the
$T^{2/3}$ width predicted in (\ref{num:ansatz}). The approach of
$T^{1/3}\gamma$ to a limiting similarity profile is indicated by the curves at
the last two times, $t=2.472$ and $2.4733$, which nearly overlap near their
extrema (their extreme values differ by $0.3\%$ in 
Figure~\ref{num:fig:sim}(a)). In contrast, the rescaled curvature peak
$T^{2/3}\kappa_{\max}$ is still rising, from $4.09$ to $4.22$ between the same
two times (Figure~\ref{num:fig:sim}(b)), so the amplitude of $\kappa$ has not
yet reached its asymptotic scaling.

\begin{figure}[htbp]
\centering
\includegraphics[width=\textwidth]{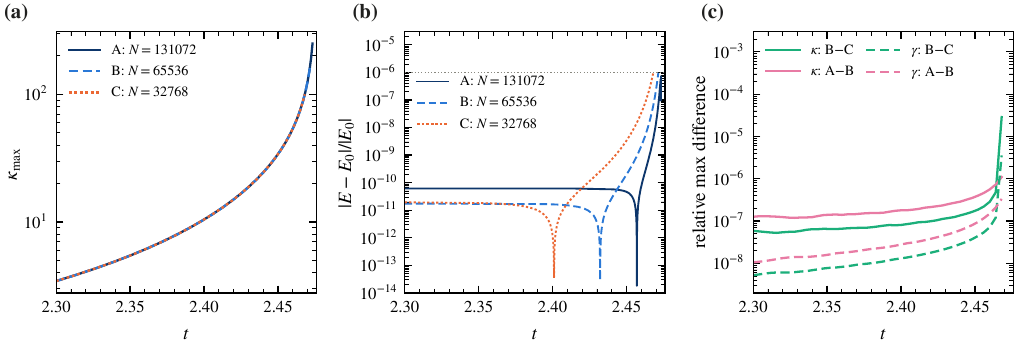}
\caption{Convergence check with runs A ($N=131072$, $\Delta t=2.5\times10^{-5}$), B ($N=65536$,
$\Delta t=5\times10^{-5}$) and C ($N=32768$, $\Delta t=10^{-4}$). (a) Maximum curvature; each run ends
at its last step with $|\mathcal{H}-\mathcal{H}_0|/|\mathcal{H}_0|\le10^{-6}$. (b) Relative energy drift; the dotted line is the
tolerance $10^{-6}$. (c) Largest pointwise difference of the $\kappa$ and $\gamma$ profiles between
successive runs, relative to their maxima.}
\label{num:fig:cmp}
\end{figure}

The accuracy of the computations is shown in Figure \ref{num:fig:cmp}, which
compares the three runs. The maximum curvatures are indistinguishable on the
scale of the plot (Figure \ref{num:fig:cmp}(a)), and each refinement (doubling $N$
and halving $\Delta t$) moves the time at which the energy tolerance is first
exceeded closer to $t_c$ (Figure \ref{num:fig:cmp}(b)).  For $t \leq 2.46$, the runs agree to within about $10^{-7}$ in $\gamma$ and
$10^{-6}$ in $\kappa$, relative to their maxima (Figure \ref{num:fig:cmp}(c)).
During this time, the difference between runs A and B is about twice that
between runs B and C. Since discretization error would decrease under
refinement, this increase is likely due to accumulation of round-off error, which grows with
$N$ and with the number of time steps. For $t \leq 2.38$, the energy drift
likewise grows with $N$, from $2\times10^{-11}$ in runs B and C to
$6\times10^{-11}$ in run A (Figure \ref{num:fig:cmp}(b)). Momentum and circulation
are conserved to $1.4\times10^{-12}$ and $3\times10^{-17}$, respectively. The
computed solutions are thus accurate well beyond what the similarity analysis
requires.

\begin{figure}[htbp]
\centering
\includegraphics[width=\textwidth]{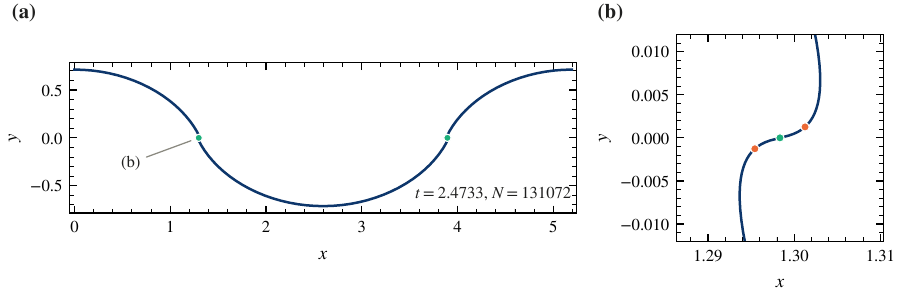}
\caption{The interface at the final time, $t=2.4733$, of run A ($N=131072$,
$\Delta t=2.5\times10^{-5}$, $\tau=0.025$), reconstructed from $\theta$ with $\alpha$ as arclength.
(a) One period; green dots mark $\alpha=\pi/2$ and its mirror image $\alpha=3\pi/2$. (b) Close-up around the point $\alpha=\pi/2$ indicated in (a), showing the kink; orange dots mark the
two curvature peaks at $\alpha=\pi/2\pm\delta$.}
\label{num:fig:interface}
\end{figure}

Figure~\ref{num:fig:interface} shows the interface at the final time of run~A,
$t=2.4733$. Since the model \eqref{thetaHamiltonianModel}  evolves only $\theta$ and $\gamma$, we reconstruct
the interface by taking $\alpha$ as arclength (so that $s_\alpha=1$), consistent with
the assumption implictly made in the model when neglecting factors of $\frac{2\pi}{L}$ that  $L=2\pi.$ The interface is then recovered by integrating
$x_\alpha=\cos\theta$, $y_\alpha=\sin\theta$. With this choice the horizontal period is $2\pi\langle\cos\theta\rangle$, where
$\langle\cdot\rangle$ denotes the mean over $[0,2\pi)$. The horizontal period therefore varies in
time. One could instead plot
the interface with a fixed horizontal period of $2\pi$ and varying $s_\alpha$ and $L$ in time.  At each time this amounts to scaling all lengths by $1/\langle\cos\theta\rangle$,
so the shape in Figure \ref{num:fig:interface} is unchanged; only the scales on
the $x$ and $y$ axes would change.

On the
scale of a wavelength the interface appears smooth (Figure \ref{num:fig:interface}(a)); the nearly singular
structure becomes visible only on a magnified scale
(Figure \ref{num:fig:interface}(b)). There the interface has formed a small kink where the tangent angle changes by about 
$80^\circ$ going from $\alpha=\pi/2$ to $\alpha= \pi/2 \pm 0.01$. 
The change in $\theta$ is
concentrated near the two curvature peaks at $\alpha=\pi/2\pm\delta$, $\delta=0.0032$, where
$|\kappa|=249$. The similarity scaling implies that the extent of the kink shrinks like
$T^{2/3}$, while the angle through which the interface turns across it stays fixed ($p=\nu$).

\section*{Acknowledgments}
The first author is very grateful to John Hunter for developing the model \eqref{thetaHamiltonianModel}, \eqref{gammaHamiltonianModel} and its Hamiltonian
\eqref{theHamiltonian} together with him at the board in Hunter's office one afternoon, quite a few years ago.
{\bf AI usage statement: }The authors used generative AI tools (Claude Opus 5.5) to assist with code generation, figure production, and manuscript writing. All code generated by the AI was independently tested by the authors.

\bibliographystyle{plain} 
\bibliography{hamiltonianModelBlowup.bib}{}

\end{document}